\documentclass[10pt,conference]{IEEEtran}

\usepackage{amsmath}
\usepackage{booktabs}
\usepackage{multirow}
\usepackage{xspace}
\usepackage{cite}
\usepackage{graphicx}
\usepackage[table,dvipsnames]{xcolor}
\usepackage{colortbl}
\usepackage{stfloats}
\usepackage[hidelinks]{hyperref}
\usepackage{soul}
\soulregister\cite7
\soulregister\ref7

\newif\ifshowchanges
\showchangesfalse
\sethlcolor{yellow}
\ifshowchanges\newcommand{\chg}[1]{\hl{#1}}\else\newcommand{\chg}[1]{#1}\fi

\newcommand{\rankA}[1]{\cellcolor{Green!25}{#1}}
\newcommand{\rankB}[1]{\cellcolor{GreenYellow!25}{#1}}
\newcommand{\rankC}[1]{\cellcolor{Yellow!25}{#1}}
\newcommand{\rankD}[1]{\cellcolor{Orange!25}{#1}}
\newcommand{\rankE}[1]{\cellcolor{Red!25}{#1}}
\newcommand{\rankF}[1]{\cellcolor{Red!40}{#1}}

\newcommand{\R}[2]{%
  \ifcase#1 \or\rankA{#2}\or\rankB{#2}\or\rankC{#2}\or
            \rankD{#2}\or\rankE{#2}\else\rankF{#2}\fi}

\newcommand{\etal}{et al.\xspace}

\newcommand{\takeaway}[1]{\par\smallskip\noindent\colorbox{black!8}{\parbox{0.95\columnwidth}{\small #1}}\par\smallskip}

\definecolor{keyfindingcolor}{HTML}{5B2C6F}
\definecolor{sigp}{HTML}{C8E6C9}
\definecolor{effL}{HTML}{A5D6A7}
\definecolor{effM}{HTML}{C8E6C9}
\definecolor{effS}{HTML}{E8F5E9}
\newcommand{\keyfinding}[1]{\textcolor{keyfindingcolor}{\textbf{\textit{#1}}}}

\title{From Magnetic to Sticky: A Large-Scale Study of How Corporate Involvement \chg{Relates to} OSS}

\author{\IEEEauthorblockN{Mohamed Ouf}
\IEEEauthorblockA{\textit{Queen's University} \\
Kingston, Canada \\
24blr2@queensu.ca}
\and
\IEEEauthorblockN{Mariam Guizani}
\IEEEauthorblockA{\textit{Queen's University} \\
Kingston, Canada \\
mariam.guizani@queensu.ca}}

\definecolor{NewContentColor}{RGB}{0,84,159}
\definecolor{QueryColor}{RGB}{200,0,0}
\definecolor{MariamColor}{RGB}{214,40,120}
\definecolor{AshrafColor}{RGB}{0,128,64}
\newif\ifshownew \shownewfalse

\begin{document}

\maketitle
\begin{abstract}
Companies now supply much of the development behind widely used 
open-source software, yet little is known about how the 
\emph{degree} of corporate involvement relates to a project's 
community and code. We study 1,540 GitHub projects (11.7M commits) 
stratified into four \chg{corporate involvement} levels and find that \chg{the level is associated with} \emph{who} builds a project and \emph{how} they work, but not \chg{with} \emph{what} they build. Corporate-dominated 
projects are dominated by a single company (a median 90\% of 
corporate commits, versus 51\% in community-driven ones) and form 
stable, high core retention communities, yet attract the fewest \chg{new contributors} and show the most negative contributor retention. Fewer newcomers 
reach core-contributor status under high corporate involvement 
(8.6\% versus 13.4\%), but those who do stay substantially longer 
and commit mostly during weekday office hours. Finally, \chg{shifts in a project's corporate involvement coincide with shifts in its code quality: where involvement rises}, critical defects fall by 28\% and documentation 
grows by 17\%, but complexity increases\chg{. Where} it recedes, the pattern reverses. Corporate involvement is not a binary trait but a spectrum along which \chg{stability comes with less community openness and maintainability with less code simplicity}.
\end{abstract}

\section{Introduction}\label{sec:intro}

Open Source Software (OSS) is central to modern software development, and corporate involvement has become a defining feature of how it is built. Corporate contributors account for over 85\% of commits in the Linux kernel~\cite{corbet2017linux} and 80\% in OpenStack~\cite{zhang2022dominance}, and roughly half of all commits in established projects are paid work~\cite{riehle2014paid}. Corporate participation has been documented across ecosystems from Debian~\cite{robles2007corporate} to Rust~\cite{zhang2024rust}. OSS began as the work of volunteers and has evolved into a model that combines paid and unpaid work~\cite{bonaccorsi2006motivations,robles2007corporate}. Companies now treat OSS as a strategic asset and invest in the projects their products depend on~\cite{guizani2023rules}. Corporate involvement varies widely, from projects built almost entirely by volunteers to those a single company sustains~\cite{wachs2025anchor}. Community-driven and company-backed projects represent distinct OSS sub-genres, so findings from one may not generalize to the other~\cite{ouf2026typology}.

Empirical work on company-backed OSS has largely examined \emph{whether} companies contribute, not \emph{how} their involvement relates to a project's contributor community and development practices. Prior studies examine corporate participation within a single ecosystem, such as company turnover and corporate dominance in OpenStack~\cite{zhang2022turnover,zhang2022dominance}, or compare corporate and volunteer contributors within a single high-profile project~\cite{zhang2024rust}. There is a lack of research that investigates the different levels of open source corporate involvement at scale. A systematic review of 105 studies~\cite{li2025slr} names this missing cross-project comparison as an open gap. 

To answer this, we present the first large-scale empirical study comparing company-backed OSS projects across four \chg{corporate involvement} levels: \textsc{community-driven}, \textsc{moderate-balanced corporate}, \textsc{majority-corporate}, and \textsc{corporate-dominated}. We analyze 1{,}540 GitHub projects (11.7M commits) and examine (1) project structure and practices, including how contributions are distributed and project stability, (2) contributor dynamics, including contributor retention and working-time patterns, and (3) the evolution of corporate involvement over a project's lifespan and its association with code quality. The following questions guide our investigation:

\textbf{RQ1. }\textit{How Does Corporate Involvement \chg{Relate to} Project Structure and Practices?}
\\
Higher corporate involvement is associated with more stable communities. \textsc{Corporate-dominated} projects show lower contributor join and leave rates than \textsc{community-driven} ones.

 \textbf{RQ2. }\textit{How Does Corporate Involvement \chg{Relate to} Contributor Dynamics?}
\\
Under higher corporate involvement, newcomers attain core-contributor status less often than in \textsc{community-driven} projects (8.6\% versus 13.4\%), yet those who do stay in the project for significantly longer.

 \textbf{RQ3. }\textit{How Does Corporate Involvement Change Over a Project's Lifespan?}
\\
 Over a project's lifespan, \chg{the corporate share} most often remains steady. When it does change (i.e., increasing or decreasing over time), the change is associated with a shift in code quality: an increase in corporate involvement is associated with fewer critical defects but more complex code, and the association reverses as corporate involvement declines.
\\
This paper makes the following contributions:

\begin{enumerate}
\item We show that a project's \chg{corporate involvement} level is associated with the stability and structure of its community but not with the type of development work its contributors perform.
\item We characterize a committed core that is harder to reach yet retained longer under higher corporate involvement, together with a code-quality trade-off that accompanies shifts in corporate involvement over a project's lifespan.
\item We share insights and actionable recommendations for companies, maintainers, and researchers.
\item We provide a replication package containing the dataset, analysis scripts, and supplementary material~\cite{replication2026}.
\end{enumerate}

\section{Related Work}

Corporate involvement has become a defining feature of modern open-source software, and projects vary widely in the level of corporate involvement. Spinellis~\etal~\cite{spinellis2020} assembled a dataset of 17,264 enterprise-associated projects. Li~\etal~\cite{li2025slr} reviewed 105 studies on commercial participation in OSS. For instance, Guizani~\etal~\cite{guizani2023rules} found that companies are driven by four motivation categories,  Founder's Vision, Reputation, Business Advantage, and  Reciprocity, with coopetition, the simultaneous collaboration  and competition among companies, identified as a key business 
advantage motivator.

Contributor retention and community structure are central to a project's sustainability. Mockus~\etal~\cite{mockus2002} established the core-periphery model in Apache, where a small core produces most of the code. Avelino~\etal~\cite{avelino2016truck} captured this concentration through the truck (bus) factor. Crowston and Howison~\cite{crowston2006centralization} showed that OSS teams are more centralized than assumed. Steinmacher~\etal~\cite{steinmacher2015barriers} identified 58 barriers that newcomers face. Guizani~\etal found that these challenges persist beyond onboarding~\cite{guizani2021long}, showing that poor code quality and delays in contribution review affect contributors throughout their engagement. Contributor retention reflects a project's ability to both attract and keep contributors, and researchers treat it as a key health indicator ~\cite{feng2022case, guizani2025community, goggins2021making}.

Prior research shows that retention further depends on early participation~\cite{zhou2012ltc, xiao2023early} and on whether newcomers contribute only once~\cite{pinto2016casual}. Open Source for Social Good (OSS4SG) projects tend to have higher contributor retention than conventional OSS projects~\cite{ouf2026oss4sg,ouf2026thesis,ouf2026typology}. Newcomers follow different paths to core membership~\cite{OufEase2026_long_paper}, and their first contribution type \chg{relates to} their later activity~\cite{Ouf_ease2026_short}. Calefato~\etal~\cite{calefato2022inactivity} found that prolonged core-developer inactivity often becomes permanent, and N\'emeth and Wachs~\cite{wachs2025anchor} showed that the withdrawal of a dominant corporate sponsor is associated with a change in project activity. We extend this research by examining how retention and community structure differ across the four levels of corporate involvement.

When developers work and what they commit vary across projects and characterize how development effort is distributed. Claes~\etal~\cite{claes2018programmers} analyzed 86 OSS projects and found that working-time patterns vary. Swanson~\cite{swanson1976maintenance} introduced the corrective, adaptive, and perfective taxonomy, and Mockus and Votta~\cite{mockus2000changes} operationalized this taxonomy for version control. Jiang~\etal~\cite{jiang2017commit} generated commit messages from code diffs, and Zeng~\etal~\cite{zeng2025conventional} reported differences in Conventional Commits adoption across project types.

To our knowledge, no prior work has examined how projects differ across \chg{corporate involvement} levels or how their corporate involvement evolves over time. We address this gap with a large-scale analysis of 1,540 projects and 11.7 million commits across four levels of corporate involvement.

\section{Dataset and Methodology}\label{sec:dataset}

\textbf{Dataset construction.} We start with Spinellis et al.'s~\cite{spinellis2020} dataset of 17,264 enterprise-associated GitHub repositories, whose corporate identification is manually validated at 89\% accuracy. \chg{Since it holds only enterprise projects, we add low-corporate projects from GitHub search to span the full range of corporate involvement.} We follow Pantiuchina et al.~\cite{pantiuchina2021} and filter out toy, personal, and inactive repositories~\cite{kalliamvakou2016}. We keep projects \chg{from both sources} with at least (1) 10 contributors, (2) 500 commits, (3) 50 closed pull requests, (4) more than one year of history, and (5) a commit in the last year. After filtering, 2,475 projects remain, totaling 18.9M commits. We clone each repository to extract its full commit history and use the GitHub API to collect pull requests and issues with their comment threads. \chg{Both sources then share the same identity resolution and email classification.}

\textbf{Bot removal.} We remove bot commits following the detection method of Dey et al.~\cite{dey2020bots}, matching known bot names, email patterns, and the \texttt{[bot]} suffix.

\textbf{Contributor identity and email classification.} A single developer can commit under multiple names and addresses, so we resolve identities before classifying contributors. We evaluate three methods: email-based matching, username-and-email normalization following Zhu and Wei~\cite{zhu2019}, and the machine-learning matcher of Amreen et al.~\cite{amreen2020identity}. All three yield contributor counts that do not differ (\chg{Kruskal{--}Wallis}, $p=0.94$), \chg{and we adopt the username-and-email normalization because it is deterministic and needs no trained model. It} reduces the contributor count by 8.9\%. We classify each resolved contributor by email domain, adapting the domain blacklist of Spinellis et al.~\cite{spinellis2020} and applying it at the commit level to each author email, an established practice in corporate-OSS studies~\cite{zhang2022dominance, riehle2014paid, guizani2025community}. We classify an address as personal when it comes from a free provider, an open-source foundation, or an educational institution, or is a GitHub privacy address, and as corporate otherwise. We exclude automated addresses, such as continuous-integration and service accounts, along with unparsable or empty email strings.

\textbf{Measuring corporate involvement.} We define Total Corporate Participation (TCP) as the share of a project's commits that come from corporate domains. We classify resolved contributors rather than raw addresses, so a developer who uses both a corporate and a personal address counts as one contributor, though each commit is classified by \chg{its own email, so TCP does not depend on identity resolution}. Email-domain classification can err in both directions, missing employees who commit only from personal addresses and labeling personal or custom domains as corporate. We therefore treat TCP as an approximate measure rather than an exact count. \chg{Such errors matter only when they move a project across a level cutoff, which we test in Section~\ref{sec:threats}.}

\textbf{\chg{Corporate involvement} levels.} We split the 2,475 filtered projects into four \chg{corporate involvement} levels by their \chg{measured} TCP\chg{, regardless of source}. We experimented with methods for placing the boundaries, such as a Gaussian mixture model and Jenks natural breaks \cite{jenks1967}, which reach similar fit, and we adopt interpretable boundaries that leave each level enough projects for stratified sampling. The four levels are \textsc{community-driven} ($[0\%, 20\%)$), \textsc{moderate-balanced corporate} ($[20\%, 50\%)$), \textsc{majority-corporate} ($[50\%, 70\%)$), and \textsc{corporate-dominated} ($[70\%, 100\%]$). \chg{Following prior work~\cite{OufEase2026_long_paper}, we stratify each level by programming language, popularity (GitHub stars), and maturity (age in years), and draw 385 projects per level across the strata.} At 95\% confidence and 5\% margin of error~\cite{cochran1977sampling}, this yields a final sample of 1,540 projects. After bot removal, this sample comprises 11.7M commits, 2.6M pull requests, and 1.1M issues. \chg{The replication package details the search queries and dates, the balancing rules, and balance tables before and after sampling.} We re-run the analysis under Jenks-natural-breaks boundaries~\cite{jenks1967} as a robustness check (Section~\ref{sec:threats}).

\textbf{Statistical analysis.} We test each continuous metric with the \chg{Kruskal{--}Wallis} test and report epsilon-squared for effect size~\cite{tomczak2014}. We apply the Benjamini-Hochberg procedure to control the false discovery rate across all metrics tested~\cite{benjamini1995fdr}. When an omnibus test is significant, we run Dunn post-hoc tests with Holm correction and report pairwise Cliff's delta~\cite{romano2006}. For categorical metrics we use the chi-squared test with Cramer's V. We treat a difference as practically meaningful only when it reaches a medium-or-large effect~\cite{sullivan2012}.

\section{RQ1: How Does Corporate Involvement \texorpdfstring{\chg{Relate to}}{Relate to} Project Structure and Practices?}\label{sec:rq1}

\subsection{Motivation}

RQ1 compares contribution structure, contributor retention, development practices, and types of development work across the four corporate involvement levels (see Section~\ref{sec:dataset}).

\subsection{Approach}

We run four analyses, each computed at the project level and compared across the four levels of corporate involvement with an omnibus test: Kruskal--Wallis for the continuous metrics and chi-squared for the categorical metrics.

\subsubsection{Contribution Structure}
We measure how a project's corporate commits are distributed across the companies involved. We identify each company by its contributors' email domain and order the companies by their share of the project's corporate commits, $p_1 \ge \dots \ge p_m$. From this ordering we take the top-company share, $\mathrm{CR1}=p_1$, the share of corporate commits from the single largest company, and the \chg{Elephant Factor}, the smallest number of companies $k$ whose combined share $p_1+\dots+p_k$ reaches half of those commits \cite{zhang2022dominance}. The Herfindahl--Hirschman Index \cite{rhoades1993} measures company dominance as $\mathrm{HHI} = \sum_{i=1}^{m} s_i^2$, the sum of the squared company percentages $s_i \in [0,100]$. The index approaches $0$ when contributions are evenly distributed across many companies and equals $10{,}000$ when a single company accounts for all corporate commits.

We then measure how a project's commits are split across its contributors. Core contributors are the smallest set whose commits make up 80\% of the project's commits \cite{mockus2002,yamashita2015pareto}. The normalized bus factor adapts the truck factor of Avelino \etal~\cite{avelino2016truck} to a percentage: the share of core contributors who together account for half of the commits. The Gini coefficient measures how evenly commits spread across contributors \cite{gini1912}. It ranges from 0 (when everyone commits equally) to 1 (when one person contributes all commits):
\[
G = \frac{n}{n-1}\left(\frac{2\sum_{i=1}^{n} i\,x_{(i)}}{n\sum_{i=1}^{n} x_{(i)}} - \frac{n+1}{n}\right),
\]
where $x_{(1)} \le \dots \le x_{(n)}$ are the contributors' commit counts in ascending order and the $n/(n-1)$ term corrects for small teams. We also report the corporate-core ratio, the proportion of a project's core contributors who are affiliated with a company.

\subsubsection{Contributor Retention and Project Stability}
We measure contributor join and leave dynamics with the quadrant model of Ferreira \etal~\cite{ferreira2020turnover}, as applied to open-source communities in prior work \cite{ouf2026oss4sg,ouf2026agents}. We split each project's history into three-month windows and, for each window $t$, compute a join rate $\mathrm{Join}(t) = N_{\mathrm{new}}(t)/N_{\mathrm{act}}(t)$ and a leave rate $\mathrm{Leave}(t) = N_{\mathrm{leave}}(t)/N_{\mathrm{act}}(t)$, where $N_{\mathrm{act}}(t)$ counts the contributors active in $t$, $N_{\mathrm{new}}(t)$ those whose first commit falls in $t$, and $N_{\mathrm{leave}}(t)$ those absent for the five months after $t$, a buffer that separates \chg{leaving} from a brief break \cite{ouf2026oss4sg}. For each window we combine the two rates into a retention ratio
\[
\mathrm{Retention}(t) = \frac{\mathrm{Join}(t)-\mathrm{Leave}(t)}{\mathrm{Join}(t)+\mathrm{Leave}(t)} \in [-1,1].
\]
The ratio approaches $-1$ when far more contributors leave than join, $+1$ when far more join than leave, and $0$ when the two are balanced. We average the retention ratio over a project's windows and compare the average across the four corporate involvement levels. \chg{We also classify each project into} one of four profiles, splitting at the median join rate and the median leave rate: \textsc{Stable} (low join, low leave), \textsc{Unstable} (high join, high leave), \textsc{Attractive} (high join, low leave), and \textsc{Unattractive} (low join, high leave). We call a project \emph{sticky} when its leave rate is low and \emph{magnetic} when its join rate is high \cite{ouf2026oss4sg}.

\subsubsection{Development Practices}
We operationalize three dimensions of each project's development practices using issue handling efficiency, evidence of active development on GitHub (vs. mirrored development activity), and commit message conventions. For issue handling efficiency, we compute the median time to close an issue and the percentage of issues closed within a week, after excluding bot-flagged contributors \cite{dey2020bots} and non-relevant issues, such as those labeled ``stale'', ``duplicate'', ``wontfix'', or ``invalid''. We use a one-week window, with one-day and two-week windows as a sensitivity check.

To test whether a project is developed on GitHub or  uses GitHub as a mirror, we compute its pull-request-to-commit ratio $\rho = N_{\mathrm{PR}}/N_{\mathrm{commit}}$ and issue-to-commit ratio $\iota = N_{\mathrm{issue}}/N_{\mathrm{commit}}$. We flag a project as a \emph{mirror} when both $\rho$ and $\iota$ fall below 0.10 \chg{(sensitivity in replication package)}. For commit message conventions, we compute the median subject length \cite{jiang2017commit} and  the percentage of commit subject lines following the Conventional Commits format, which begins the subject with a typed prefix such as \texttt{fix:} or \texttt{feat:} \cite{zeng2025conventional}.

\subsubsection{Types of Development Work}
We classify the type of development work associated with each commit using existing taxonomy \cite{swanson1976maintenance, mockus2000changes}. 
We label each non-merge commit as \emph{corrective} (fix, bug), \emph{adaptive} (add, feature), or \emph{perfective} (refactor, document, test) using keyword-based classification of its subject line. A commit is unclassified if its subject line does not match any keywords. We detect merge commits using parent hashes rather than commit message text. For each type $k$ we report its proportion of the project's non-merge commits, $\mathrm{prop}_k = N_k/N$, where $N_k$ is the number of commits of type $k$ and $N$ the number of non-merge commits.

\subsection{Findings}
Across the four corporate involvement levels, we find differences in contribution structure, contributor retention, and development practices, but not in the type of development work performed (see Table~\ref{tab:rq1results}).

\begin{table}[t]
\centering
\small
\setlength{\tabcolsep}{6pt}
\caption{Median share of corporate commits held by each project's top three companies, by corporate involvement level.}
\label{tab:companyshare}
\begin{tabular}{@{}lrrr@{}}
\toprule
\textbf{Involvement level} & \textbf{Top 1} & \textbf{Top 2} & \textbf{Top 3} \\
\midrule
\textsc{Community-Driven}            & 51\% & 13\% & 7\% \\
\textsc{Moderate-Balanced Corporate} & 74\% & 11\% & 3\% \\
\textsc{Majority-Corporate}          & 86\% & 6\%  & 2\% \\
\textsc{Corporate-Dominated}         & 90\% & 5\%  & 1\% \\
\bottomrule
\end{tabular}
\end{table}

\begin{table}[t]
\centering
\caption{Median of each metric by corporate involvement level. Brackets give each metric's unit/range. Effect size $\varepsilon^2$ is labeled L/M/S/n (large/medium/small/negligible) and shaded by magnitude. The $p$-value is BH-corrected and shaded green when significant ($p<.05$). $^\dagger$Mirror rate is categorical ($\chi^2$, Cram\'er's $V$).}

\label{tab:rq1results}
\footnotesize
\setlength{\tabcolsep}{2.5pt}

\resizebox{\columnwidth}{!}{%
\begin{tabular}{@{}lrrrrrc@{}}
\toprule
\textbf{Metrics} & \textbf{\shortstack{Community-\\Driven}} & \textbf{\shortstack{Moderate-Balanced\\Corporate}} & \textbf{\shortstack{Majority-\\Corporate}} & \textbf{\shortstack{Corporate-\\Dominated}} & \textbf{$p$-value} & \textbf{\shortstack{Effect\\size}} \\
\midrule
\rowcolor{gray!15}\multicolumn{7}{@{}l}{\textbf{Contribution Structure}} \\
Top-company share [\%] & 51 & 74 & 86 & 90 & \cellcolor{sigp}$<$.001 & \cellcolor{effL}L \\
HHI [0--10k] & 3358 & 5802 & 7424 & 8185 & \cellcolor{sigp}$<$.001 & \cellcolor{effL}L \\
Elephant factor [\#companies] & 1 & 1 & 1 & 1 & .12 & n \\
Corporate core [\%] & 8 & 43 & 60 & 80 & \cellcolor{sigp}$<$.001 & \cellcolor{effL}L \\
Core contributors [\%] & 6 & 11 & 13 & 11 & \cellcolor{sigp}$<$.001 & \cellcolor{effM}M \\
Gini [0--1] & 0.90 & 0.80 & 0.80 & 0.90 & \cellcolor{sigp}$<$.001 & \cellcolor{effM}M \\
Normalized bus factor [\%] & 10 & 30 & 30 & 40 & \cellcolor{sigp}$<$.001 & \cellcolor{effM}M \\
\midrule
\rowcolor{gray!15}\multicolumn{7}{@{}l}{\textbf{Contributor Retention and Project Stability}} \\
Join rate [\%] & 46 & 37 & 33 & 30 & \cellcolor{sigp}$<$.001 & \cellcolor{effM}M \\
Leave rate [\%] & 53 & 49 & 44 & 40 & \cellcolor{sigp}$<$.001 & \cellcolor{effM}M \\
Retention ratio [$-1, 1$] & $-$0.06 & $-$0.11 & $-$0.13 & $-$0.15 & \cellcolor{sigp}$<$.001 & \cellcolor{effM}M \\
\midrule
\rowcolor{gray!15}\multicolumn{7}{@{}l}{\textbf{Development Practices}} \\
Issue close time [days] & 10 & 19 & 16 & 15 & \cellcolor{sigp}$<$.001 & \cellcolor{effS}S \\
\chg{Issues closed} $\le$7 days [\%] & 47 & 39 & 38 & 39 & \cellcolor{sigp}$<$.001 & \cellcolor{effS}S \\
Mirror rate [\%]$^\dagger$ & 4 & 7 & 8 & 15 & \cellcolor{sigp}$<$.001 & \cellcolor{effS}S \\
Conventional Commits~\cite{zeng2025conventional} [\%] & 1 & 1 & 0 & 0 & \cellcolor{sigp}$<$.001 & \cellcolor{effM}M \\
\chg{Subject length} [\#chars] & 32 & 35 & 37 & 40 & \cellcolor{sigp}$<$.001 & \cellcolor{effS}S \\
\midrule
\rowcolor{gray!15}\multicolumn{7}{@{}l}{\textbf{Types of Development Work}} \\
Corrective [\%] & 19 & 19 & 17 & 18 & \cellcolor{sigp}.03 & n \\
Adaptive [\%] & 21 & 22 & 22 & 21 & .30 & n \\
Perfective [\%] & 29 & 29 & 30 & 28 & \cellcolor{sigp}.03 & n \\
\bottomrule
\end{tabular}%
}
\end{table}

\subsubsection{Contribution Structure}

\keyfinding{Across all four corporate involvement levels, corporate contributions are dominated by a single company \chg{in the typical project}.} As shown in Table~\ref{tab:companyshare}, the top contributing company accounts for up to a median of 90\% of corporate commits in corporate-dominated projects, and 51\% in community-driven projects, while the second and third companies hold far less in every level. Table~\ref{tab:rq1results} shows that the Elephant Factor equals 1 across all involvement levels, indicating that in every category at least half of all corporate commits are attributed to a single company. The Herfindahl--Hirschman Index (HHI) is consistent with this observation, indicating strong within-project single-company dominance across all levels of corporate involvement ($p < 0.001$, large effect size).

These findings contrast with prior work on OSS ecosystems, where coopetition has been identified as a motivation for corporate participation in Open Source \cite{guizani2023rules}: the second-largest company holds only 5--13\% of corporate commits (Table~\ref{tab:companyshare}).

\keyfinding{The core-contributor share is significantly larger in \textsc{moderate-balanced corporate}, \textsc{majority-corporate}, and \textsc{corporate-dominated} projects than in \textsc{community-driven} ones (Dunn post-hoc, all $p<0.001$, Cliff's $\delta$ medium to large).} Core contributors are at a median of 11\%  to 13\% of contributors in \textsc{moderate-balanced corporate} to \textsc{corporate-dominated}, compared to 6\% in \textsc{community-driven} projects. Contributions in \textsc{community-driven} projects come from a significantly smaller core than in corporate projects (Dunn post-hoc, all $p<0.001$, Cliff's $\delta$ medium to large). A median of 10\% of \textsc{community-driven} core contributors produce at least half the commits, compared to 40\% of \textsc{corporate-dominated} core contributors. The Gini coefficient remains high across all levels (0.80--0.90), indicating unequal contribution distributions regardless of corporate involvement. The corporate-core ratio rises from 8\% to 80\% as expected from the level definitions.

\newcommand{\stabilityscale}{0.9}
\begin{figure}[t]
\centering
\caption{Share of projects per stability \chg{profile} (Stable, Unstable, Attractive, Unattractive), by corporate involvement level.}
\label{fig:stability}
\includegraphics[width=\stabilityscale\columnwidth]{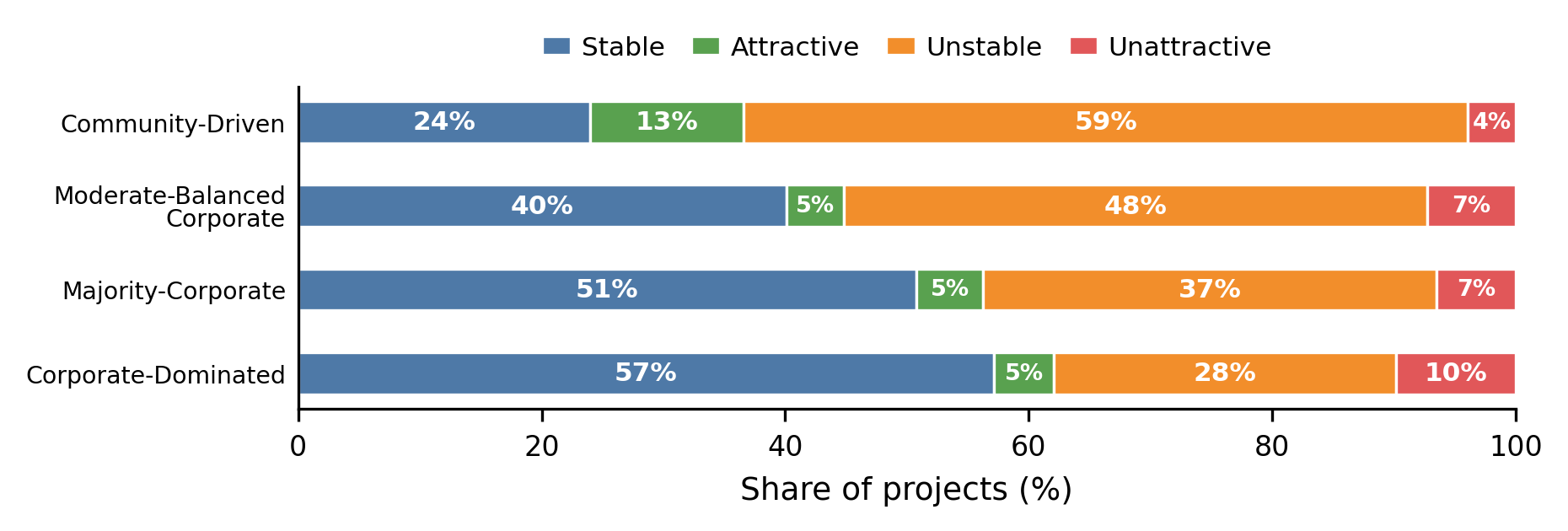}
\end{figure}

\subsubsection{Contributor Retention and Project Stability}

\keyfinding{Corporate involvement is associated with greater stability across the four levels. Indeed, the \textsc{community-driven} projects are significantly less stable than \chg{\textsc{moderate-balanced corporate}}, \chg{\textsc{majority-corporate}}, and \chg{\textsc{corporate-dominated}} projects (Dunn post-hoc, $p<0.001$, Cliff's $\delta$ small to medium).} Contributor join and leave rates are lowest in corporate-dominated projects and highest in community-driven projects, with moderate-balanced and majority-corporate projects occupying intermediate positions. Specifically, median join rates range from 30\% in corporate-dominated projects to 46\% in community-driven projects, while median leave rates range from 40\% to 53\%. As Figure~\ref{fig:stability} shows, a majority (57\%) of corporate-dominated projects are \textsc{Stable}, sticky communities, while a majority (59\%) of community-driven projects are \textsc{Unstable}, magnetic communities that attract \chg{new contributors} but do not keep them. Yet this stability reflects low join and leave rates, not growth: as Table~\ref{tab:rq1results} shows, corporate-dominated projects draw the fewest \chg{new contributors}, and their retention ratio is the most negative of the four levels (median $-0.15$ compared to $-0.06$ in community-driven projects, Cliff's $\delta$ medium).

\subsubsection{Development Practices}

\keyfinding{Corporate-dominated projects are more frequently classified as mirrors of off-GitHub development than community-driven projects, in 15\% of cases compared to 4\% (pairwise $\chi^2$, $p<0.001$, Cram\'er's $V$ small).} They also have fewer pull requests and issues per commit, significantly longer issue closing times (median 15 versus 10 days\chg{,} Dunn, $p<0.001$, Cliff's $\delta$ small), and significantly lower adoption of the Conventional Commits format (0\% versus 1\%\chg{,} Dunn, $p<0.001$, Cliff's $\delta$ medium). These differences indicate reduced GitHub-visible coordination activity in corporate-dominated projects compared to community-driven projects.

\subsubsection{Types of Development Work}
\keyfinding{Corporate involvement is not meaningfully associated with the type of development work a project does (Kruskal--Wallis, all $\varepsilon^2 \le 0.007$, negligible).} Across the four levels, corrective commits make up 17--19\% of a project's non-merge commits, adaptive 21--22\% ($p=.30$), and perfective 28--30\%. The differences across levels for corrective and perfective commits are statistically significant (Kruskal--Wallis, $p<0.05$), but their effect sizes are negligible.

\takeaway{\textbf{RQ1 Takeaway.} \textsc{Corporate-dominated} projects, where a single company contributes a median 90\% of the corporate commits (compared to 51\% in \textsc{community-driven} ones), form a more \textsc{Stable} community but attract the fewest \chg{new contributors} and carry the most negative retention ratio ($-0.15$ compared to $-0.06$ in \textsc{community-driven} ones). \textsc{Corporate-dominated} projects also more often mirror off-GitHub development (15\% compared to 4\%), though the proportions of corrective, adaptive, and perfective work differ little across the four levels.}

\section{RQ2: How Does Corporate Involvement \texorpdfstring{\chg{Relate to}}{Relate to} Contributor Dynamics?}\label{sec:rq2}

\subsection{Motivation}
Our analysis in RQ1 (see Section~\ref{sec:rq1}) revealed that the higher the corporate involvement level within a project is, the more stable its community appears from the outside. This raises a question about the people on the inside: does a contributor in a \textsc{corporate-dominated} project follow a different path than one in a \textsc{community-driven} project? To find out, we shift from the project-level to the contributor-level.

\subsection{Approach}
We measure how long newcomers take to become core contributors and how long they remain active. We analyze contributors' working-time patterns. We cluster core contributors into personas. We build a co-participation network from pull-request threads to measure the structure of collaboration.

\subsubsection{Newcomer-to-Core Pipeline and Retention}
We study two stages of the contributor lifecycle: (1) the time to core, from a newcomer's first commit to becoming a core contributor, and (2) retention, how long a core contributor then remains active. A \emph{newcomer} is a contributor whose first commit falls more than three months after the project's first commit, following Xiao et al.~\cite{xiao2023early}, who identify a project's first three months as the early-participation phase dominated by founders and initial maintainers. Both are time-to-event outcomes that we model with Cox proportional-hazards regression \cite{cox1972},
\[
h(t \mid x) = h_0(t)\,\exp(\beta^\top x),
\]
where $h_0(t)$ is the baseline hazard and $\exp(\beta_j)$ the hazard ratio for covariate $x_j$. We report the hazard ratio of each corporate involvement level compared to \textsc{community-driven} projects.

\paragraph{Becoming a core contributor}

We apply survival analysis to model the time from a contributor's first commit until they first become a core contributor~\cite{OufEase2026_long_paper}. To capture sustained core membership, we recompute each project's core set every week~\cite{baldassari2014maisqual}, dropping contributors who fall inactive, and treat a contributor's first week in the core as the event. We right-censor a contributor who departs (more than 180 days without a commit \cite{calefato2022inactivity}) or is still active at the end of the observation window, and compare the time to core across the four levels with Kaplan--Meier curves~\cite{kaplan1958} and a Cox model~\cite{cox1972} with robust standard errors clustered by project. Departure competes with reaching core, so we also estimate the cumulative incidence of reaching core with the Aalen--Johansen estimator~\cite{aalen1978} and compare it across the four levels. To control for project age~\cite{kalliamvakou2016}, we recompute both the cumulative incidence and the Cox model on projects founded between 2014 and 2018, recent enough to share a common platform era yet old enough to leave a long observable lifecycle.

\paragraph{Retaining core contributors.}
For core contributors, we model how long they remain active before leaving~\cite{OufEase2026_long_paper, calefato2022inactivity}. Departure is defined as more than 180 days without a commit and we right-censor contributors still active at the end of the observation window. Retention uses the same Kaplan--Meier and Cox estimation as the time-to-core analysis, with the Cox model adjusting for project age. Within each project we compare the retention of \emph{corporate} core contributors (those committing from a corporate email domain) and \emph{volunteer} core contributors (those who do not), with a Cox model stratified by project, giving each project its own baseline hazard.

\begin{figure*}[!tb]
\centering
\begin{minipage}[t]{0.27\textwidth}
\centering
\caption{Median contributor activity profile by corporate involvement level.}
\label{fig:rq2personas}
\includegraphics[width=\linewidth]{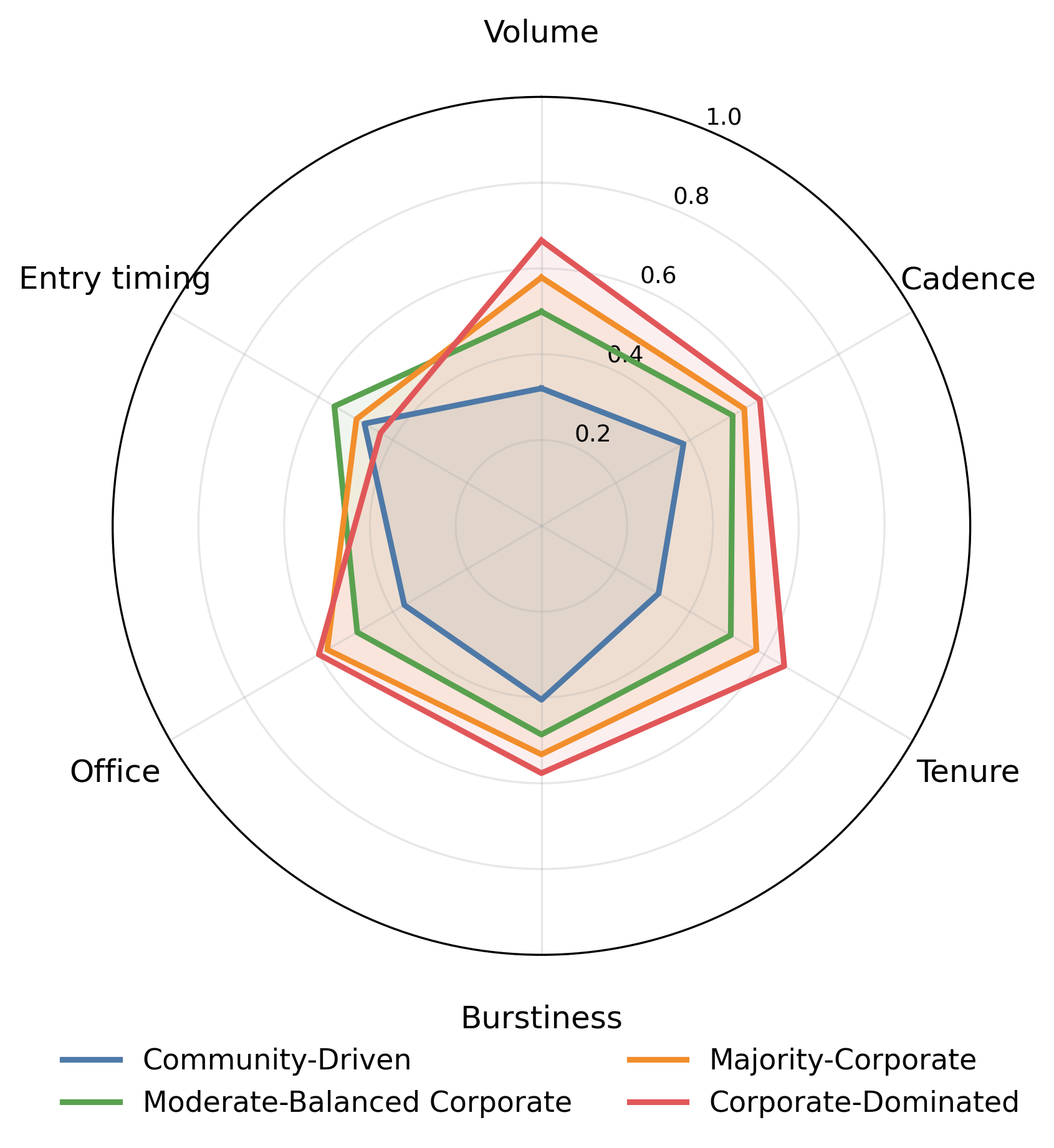}
\end{minipage}\hfill
\begin{minipage}[t]{0.66\textwidth}
\centering
\caption{Time to core and core retention by involvement level: (a) cumulative incidence of reaching core, (b) the same for projects founded 2014--2018 (age-restricted), and (c) Kaplan--Meier core retention.}
\label{fig:rq2survival}
\includegraphics[width=\linewidth]{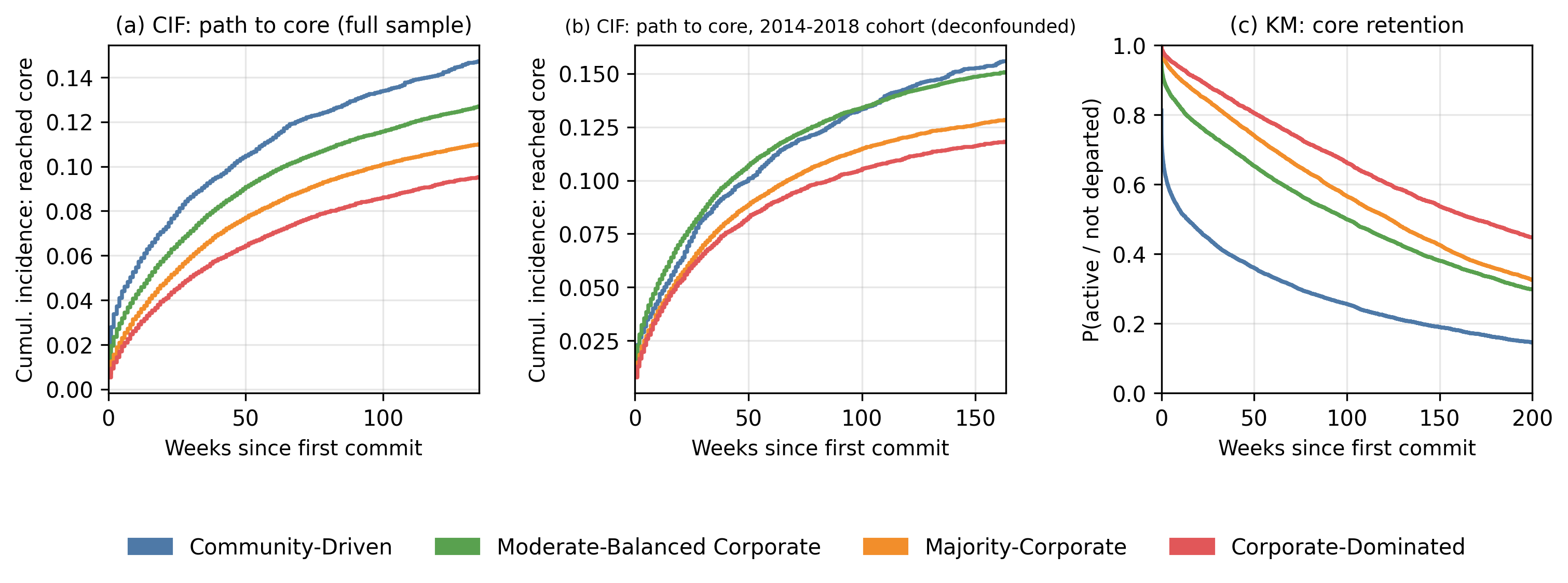}
\end{minipage}
\end{figure*}

\subsubsection{Working-Time Patterns}
We measure when contributors commit, which can separate working hours from personal time~\cite{karyotakis2025tgif, zhang2024rhythms}. %
We use the time that reflects the author's own clock when they committed rather than a single timezone assumed for the whole project~\cite{eyolfson2011}. For each contributor we compute three ratios over their timed commits (commits that carry an explicit local-time offset), and we compute the same three ratios for each project over its commits: the office ratio (weekday commits between 10:00 and 18:00 local time), the weekend ratio (commits on Saturday or Sunday), and the night ratio (commits between 00:00 and 06:00 local time)~\cite{claes2018programmers}. For a contributor with $c$ timed commits, the office ratio is $r_{\mathrm{office}} = c_{\mathrm{office}}/c$, where $c_{\mathrm{office}}$ is the number falling in office hours, and we define the weekend and night ratios the same way over their respective windows. We compare each ratio across the four levels with Kruskal--Wallis tests ($\varepsilon^2$ effect size) and Dunn post-hoc comparisons (Cliff's $\delta$). Within each project, we compare the office ratio of corporate contributors to that of volunteer contributors, testing the per-project gap with a Wilcoxon signed-rank test.

\subsubsection{Contributor Personas}
Following prior work that clusters open-source contributors into behavioral profiles from activity metrics~\cite{liu2025contributorprofiles}, we describe each core contributor by six z-scored axes: commit volume, cadence (commits per active week), tenure, burstiness (irregularity of inter-commit gaps \cite{goh2008burstiness}), office ratio (share of office-hour commits), and entry timing (first-commit week as a fraction of the project's lifespan). We cluster them with $k$-means, choosing the smallest number of personas whose gap statistic falls within one standard error of its maximum~\cite{tibshirani2001gap} and whose minimum per-cluster bootstrap Jaccard stability is at least 0.75~\cite{hennig2007stability} (selected $k=7$\chg{,} Jaccard $\ge 0.89$). Each resulting persona is a group of core contributors with a shared activity profile, which we name for its most distinctive axes (Table~\ref{tab:rq2personas}). We then model how the persona distribution varies across the four levels with a multinomial logistic regression,
\[
\log\frac{\Pr(\mathrm{persona}=j)}{\Pr(\mathrm{persona}=0)} = \gamma_j^\top x,
\]
where $x$ holds the corporate involvement level, the project's number of core contributors, the contributor's commit volume, and their most common UTC offset, and $\gamma_j$ is the coefficient vector for persona $j$ against the reference persona $0$. The relative-risk ratio $\exp(\gamma_{j\ell})$ gives the multiplicative change in the odds of persona $j$ per one-unit increase in covariate $x_\ell$. To isolate persona composition from commit volume, we refit on a volume-matched subsample. \chg{Older projects give} contributors more time to accrue tenure, so we also refit the regression with each project's log age added as a covariate.

\subsubsection{Collaboration Network Structure}
We examine how contributors collaborate in pull-request threads, following prior work on developer collaboration networks~\cite{crowston2006centralization, bird2006mining, bird2008latent}. For each project we build a co-participation graph whose nodes are the authors and commenters of pull requests, joining with an unweighted edge every pair who appear in the same thread. We measure the graph's modularity \cite{newman2006modularity},
\[
Q = \frac{1}{2m}\sum_{ij}\Big[A_{ij} - \frac{k_i k_j}{2m}\Big]\delta(\sigma_i, \sigma_j),
\]
where $A_{ij}$ is the adjacency matrix, $k_i$ the degree of node $i$, $m$ the number of edges, and $\delta(\sigma_i,\sigma_j)=1$ when nodes $i$ and $j$ fall in the same Louvain group~\cite{blondel2008louvain}. We report the median $Q$ over ten Louvain runs with distinct seeds\chg{. A} high $Q$ means contributors split into well-separated groups with few ties. We compute the same way each project's degree centralization and core-periphery fitness, and compare each measure across the four levels with Dunn post-hoc tests and Cliff's delta. The network represents a median 26 to 34\% of each project's contributors, so we treat this analysis as exploratory.

\begin{figure}[!tb]
\centering
\caption{Three co-participation-network measures by corporate involvement level. Only modularity $Q$ shows an ordered trend.}
\label{fig:rq2network}
\includegraphics[width=\columnwidth]{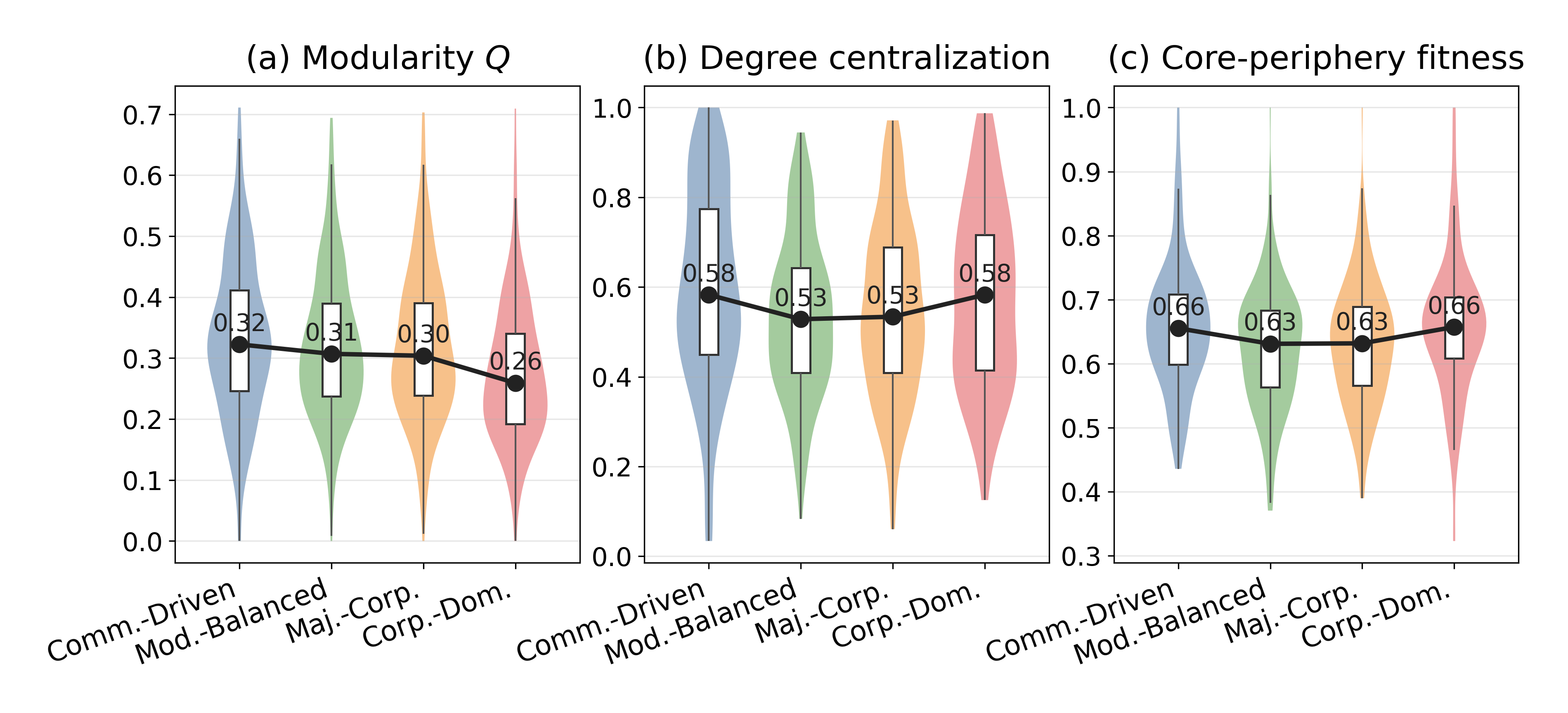}
\end{figure}

\subsection{Findings}
Table~\ref{tab:rq2medians} reports the working-time differences.  Table~\ref{tab:rq2personas} displays the persona distribution. Figure~\ref{fig:rq2survival} shows the contributor time-to-core transition, the age-restricted incidence, and retention. Figure~\ref{fig:rq2personas} reports the per-level contributor activity profile, and Figure~\ref{fig:rq2network} the three co-participation-network measures.

\begin{table}[t]
\centering
\caption{Per-level medians of the working-time ratios. Kruskal--Wallis $p$ and effect size $\varepsilon^2$ (L/M/S/n), shaded by magnitude\chg{, and} $p$ shaded green when significant ($p<.05$).}
\label{tab:rq2medians}
\footnotesize
\setlength{\tabcolsep}{2.5pt}
\resizebox{\columnwidth}{!}{%
\begin{tabular}{@{}lrrrrrc@{}}
\toprule
\textbf{Metric} & \textbf{\shortstack{Comm.\\Driven}} & \textbf{\shortstack{Mod.\\\chg{Bal.}}} & \textbf{\shortstack{Maj.\\Corp.}} & \textbf{\shortstack{Corp.\\Dom.}} & \textbf{$p$} & \textbf{Effect} \\
\midrule
Office ratio (0--1) & 0.43 & 0.62 & 0.66 & 0.66 & \cellcolor{sigp}$<$.001 & \cellcolor{effL}L \\
Weekend ratio (0--1) & 0.19 & 0.08 & 0.05 & 0.05 & \cellcolor{sigp}$<$.001 & \cellcolor{effL}L \\
Night ratio (0--1) & 0.07 & 0.05 & 0.03 & 0.03 & \cellcolor{sigp}$<$.001 & \cellcolor{effM}M \\
\bottomrule
\end{tabular}%
}
\end{table}

\subsubsection{Newcomer-to-Core Pipeline and Retention}
\keyfinding{Fewer newcomers attain core-contributor status in \textsc{corporate-dominated} projects, but those who do exhibit significantly greater longevity than their counterparts in \textsc{community-driven} projects (age-adjusted Cox, HR 0.71--0.73, $p<0.01$).} In \textsc{corporate-dominated} projects, 8.6\% of newcomers reach core-contributor status compared to 13.4\% in \textsc{community-driven} ones (see Figure~\ref{fig:rq2survival}(a), cumulative incidence, 95\% CI of the gap [0.9, 8.8] percentage points). The gap remains after restricting to projects founded 2014--2018 (age-restricted Cox, $p<0.01$\chg{,} Figure~\ref{fig:rq2survival}(b)). Retention shows a stronger signal: core contributors in \textsc{moderate-balanced corporate}, \textsc{majority-corporate}, and \textsc{corporate-dominated} projects are all significantly less likely to go inactive than those in \textsc{community-driven} projects (age-adjusted Cox, HR 0.71--0.73, all $p<0.01$\chg{,} Figure~\ref{fig:rq2survival}(c)). Within a project, corporate and volunteer core contributors show no significant difference in how long they stay active (HR 0.97, $p=0.15$). Significantly more newcomers in \textsc{community-driven} projects commit only once and never return, a median 50\% compared to 33\% in \textsc{corporate-dominated} ones (Dunn post-hoc, $p<0.001$, Cliff's $\delta$ medium).

\subsubsection{Working-Time Patterns}
\keyfinding{In \textsc{corporate-dominated} projects, a far larger share of commits fall in weekday office hours than in \textsc{community-driven} ones (Dunn post-hoc, $p<0.001$, Cliff's $\delta$ large).} A median 66\% of \textsc{corporate-dominated} projects' commits occur during office hours, compared to 43\% in \textsc{community-driven} ones, and fewer on weekends and at night (Dunn post-hoc, both $p<0.001$\chg{,} see Table~\ref{tab:rq2medians}). The same pattern holds within a project: corporate contributors contribute significantly more of their commits during office hours than volunteer contributors, by 3.4 percentage points (Wilcoxon signed-rank, $p<0.001$, rank-biserial $r=0.36$). This pattern is consistent with corporate contributors committing on employer time.

\subsubsection{Contributor Personas}
\keyfinding{Core contributors fall into seven personas, and the long-tenured founder persona is more common in \textsc{corporate-dominated} projects than \textsc{community-driven} ones (multinomial logit, relative-risk ratio 5.2, $p<0.05$).} The persona distribution (Table~\ref{tab:rq2personas}, Figure~\ref{fig:rq2personas}) shows: the long-tenured founder persona makes up 31\% of core contributors in \textsc{corporate-dominated} projects compared to 12\% in \textsc{community-driven} ones, while the off-office bursty and steady late-joiner personas are correspondingly less common (9\% and 5\% compared to 21\% and 18\%). 

The founder-persona gap holds after matching on commit volume ($\chi^2=669.1$, $p<0.001$, Cram\'er's $V=0.153$) and adjusting for project age (RRR 5.48, $p<0.05$).

\begin{table}[t]
\centering
\caption{Persona distribution by corporate involvement level (\% of the level's core contributors\chg{,} columns sum to 100).}
\label{tab:rq2personas}
\footnotesize
\setlength{\tabcolsep}{4pt}
\begin{tabular}{@{}lrrrr@{}}
\toprule
\textbf{Persona} & \textbf{\shortstack{Comm.\\Driven}} & \textbf{\shortstack{Mod.\\Bal.}} & \textbf{\shortstack{Maj.\\Corp.}} & \textbf{\shortstack{Corp.\\Dom.}} \\
\midrule
\chg{Long-tenured founder} & 12\% & 16\% & 19\% & 31\% \\
Off-office bursty & 21\% & 15\% & 10\% & 9\% \\
Steady late-joiner & 18\% & 16\% & 10\% & 5\% \\
Slow-cadence steady & 14\% & 18\% & 26\% & 21\% \\
Late-joiner office-hours & 8\% & 16\% & 16\% & 13\% \\
High-volume fast-cadence & 16\% & 11\% & 10\% & 16\% \\
Short-tenure fast-cadence & 11\% & 8\% & 9\% & 5\% \\
\bottomrule
\end{tabular}
\end{table}

\subsubsection{Collaboration Network Structure}
\keyfinding{Pull-request collaboration shows weaker community structure in \textsc{corporate-dominated} projects than \textsc{community-driven} ones (Dunn post-hoc, $p<0.001$, Cliff's $\delta$ small).} \textsc{Corporate-dominated} projects have significantly lower modularity than \textsc{community-driven} ones, 0.26 against 0.32 (Dunn post-hoc, $p<0.001$\chg{,} see Figure~\ref{fig:rq2network}): the contributors who share pull-request threads form a few large groups rather than many separate ones. Degree centralization and core-periphery fitness, which capture how much this collaboration centers on a few contributors, show no significant pairwise difference (Dunn post-hoc). Their per-level medians are highest in \textsc{corporate-dominated} and \textsc{community-driven} projects and lowest in the two middle levels (Figure~\ref{fig:rq2network}).

\takeaway{\textbf{RQ2 Takeaway.} \textsc{Corporate-dominated} projects have fewer newcomers reach core-contributor status than \textsc{community-driven} ones (8.6\% compared to 13.4\%), but retain their core contributors significantly longer (age-adjusted Cox, HR 0.71--0.73). \chg{Their commits fall} mostly in weekday office hours (66\% compared to 43\%), \chg{their core contributors} more often belong to a long-tenured persona (31\% compared to 12\%), and \chg{their contributors} collaborate in a less-fragmented \chg{co-participation} network (modularity 0.26 compared to 0.32).}

\section{RQ3: How Does Corporate Involvement Change Over a Project's Lifespan?}\label{sec:rq3}

\subsection{Motivation}
Companies' involvement in a project is not fixed. A company can adopt a project and grow its share of the work, or shift priorities and withdraw from a project the company once led~\cite{zhang2022turnover, zhang2022dominance}. RQ1 and RQ2 compare projects at a single snapshot of corporate involvement (Sections~\ref{sec:rq1} and~\ref{sec:rq2}), yet companies' involvement in a project evolves over time. This raises a temporal question: how does a project's corporate involvement evolve over its lifetime, and does that trajectory accompany a change in its code quality? 

\subsection{Approach}

To answer this question, we conduct two analyses. We: (1) classify each project's corporate-involvement trajectory over its lifetime, and (2) test whether a project's trajectory is associated with a change in its code quality.

\subsubsection{Corporate-Involvement Trajectories}

We trace a corporate-involvement trajectory for each project. Across all four corporate involvement levels, our trajectory analysis covers the 1{,}391 of 1{,}540 projects with at least four years of history~\cite{walden2021changepoints}. For each project, we split its history into consecutive three-month windows~\cite{ouf2026oss4sg} and measure the share of each window's commits that originate from corporate domains. In chronological order, these shares form the project's corporate-involvement trajectory, whose length varies with project age.

We cluster the trajectories using $k$-means with Soft Dynamic Time Warping (Soft-DTW) as the distance measure~\cite{cuturi2017softdtw}. Unlike classical DTW~\cite{sakoechiba1978}, which fixes a single alignment path, Soft-DTW uses a smoothed comparison that better handles small misalignments between series. We choose the number of clusters with the elbow method~\cite{thorndike1953belongs} and assess fit with the silhouette score~\cite{rousseeuw1987silhouette}. Finally, we measure the proportion of projects in each of the four \chg{corporate involvement} levels (Section~\ref{sec:dataset}) that follow each trajectory pattern, and test whether this distribution differs across the levels with a \chg{chi-squared} test of independence.

\subsubsection{Code Quality}

For each project, we split its corporate-involvement trajectory into a before-period and an after-period at a single change point, which we locate with the change-point method implemented in \texttt{ruptures}~\cite{truong2020ruptures} \chg{as the split where the mean corporate share differs most between the two periods}. We take two snapshots, one from the middle window of the before-period and one from the middle window of the after-period.

To measure code quality at each snapshot, we use two tools, JetBrains' Qodana~\cite{qodana} and SciTools' Understand~\cite{understand}. Qodana scans for problems such as bugs and security vulnerabilities and classifies each issue by severity. We analyze the critical (must-fix defects, e.g., null dereference), high (likely bugs or major code smells), and moderate (maintainability or style) issues. Understand computes structural metrics (Table~\ref{tab:understand_metrics}) without executing the project. We select seven Understand metrics that capture code complexity, documentation, and organization, following prior work~\cite{ouf2026oss4sg,noei2025releasewise}.

We compare each metric's change across the trajectory patterns. We normalize each project's issue counts by its number of source-code characters, and leave the structural metrics at their raw values. For each metric, we compute the percentage change\chg{, $\Delta$,} from the before-snapshot to the after-snapshot. We group the projects by trajectory pattern and apply the Scott--Knott ESD test~\cite{scott1974cluster,tantithamthavorn2017esd} to each metric's $\Delta$ values, sorting the patterns into ranked groups that differ significantly with at least a medium effect size. %

\begin{table}[t]
\centering
\small
\setlength{\tabcolsep}{4pt}
\caption{Code quality metrics from Understand measured at each snapshot.}
\label{tab:understand_metrics}
\begin{tabular}{@{}lp{0.58\columnwidth}@{}}
\toprule
\textbf{Metric} & \textbf{Definition} \\
\midrule
Cyclomatic complexity & Independent paths through the code. \\
Max nesting depth     & Deepest nested loops and conditionals. \\
Max inheritance depth & Longest class inheritance chain. \\
Comment-to-code ratio & Comment lines per line of code. \\
Methods               & Methods per class, including inherited. \\
Functions             & Function declarations per file. \\
Declared methods      & Methods declared per class, excluding inherited. \\
\bottomrule
\end{tabular}
\end{table}

\begin{table*}[!t]
    \centering
    \caption{Median code-quality change $\Delta$ per trajectory (before- to after-snapshot), Scott--Knott rank in parentheses\chg{. Cells} sharing a color share a cluster. Rank~1 is the most favorable change: the largest drop in issues, complexity, and size, and the largest rise in documentation. \textsc{Increasing}: corporate share grows over a project's life\chg{.} \textsc{Decreasing}: it recedes\chg{.} \textsc{Steady}: roughly constant.}
    \label{tab:rq3_quality}
    \resizebox{\linewidth}{!}{%
    \begin{tabular}{lcccccccccc}
    \toprule
    & \multicolumn{3}{c}{\textbf{Issue Severity}}
    & \textbf{Documentation}
    & \multicolumn{6}{c}{\textbf{Complexity and Organization}} \\
    \cmidrule(lr){2-4}\cmidrule(lr){5-5}\cmidrule(lr){6-11}
    \textbf{Trajectory}
    & \textbf{Critical} & \textbf{High} & \textbf{Moderate}
    & \textbf{Comment/Code}
    & \textbf{Cyclomatic} & \textbf{Max Nest.} & \textbf{Max Inher.}
    & \textbf{Methods} & \textbf{Functions} & \textbf{Decl. Meth.} \\
    \midrule
    
    \textsc{Increasing}
    & \rankA{$-28\%$ (1)}
    & \rankE{$+9\%$ (3)}
    & \rankE{$+11\%$ (3)}
    & \rankA{$+17\%$ (1)}
    & \rankE{$+10\%$ (3)}
    & \rankC{$+5\%$ (2)}
    & \rankC{$+1\%$ (1)}
    & \rankE{$+8\%$ (3)}
    & \rankC{$+5\%$ (2)}
    & \rankE{$+7\%$ (3)} \\
    
    \textsc{Steady}
    & \rankC{$-5\%$ (2)}
    & \rankC{$+1\%$ (2)}
    & \rankC{$-2\%$ (2)}
    & \rankC{$+3\%$ (2)}
    & \rankC{$+2\%$ (2)}
    & \rankC{$+1\%$ (2)}
    & \rankC{$0\%$ (1)}
    & \rankC{$+2\%$ (2)}
    & \rankC{$+1\%$ (2)}
    & \rankC{$+2\%$ (2)} \\
    
    \textsc{Decreasing}
    & \rankE{$+12\%$ (3)}
    & \rankA{$-13\%$ (1)}
    & \rankA{$-16\%$ (1)}
    & \rankE{$-8\%$ (3)}
    & \rankA{$-5\%$ (1)}
    & \rankA{$-4\%$ (1)}
    & \rankC{$-1\%$ (1)}
    & \rankA{$-4\%$ (1)}
    & \rankA{$-3\%$ (1)}
    & \rankA{$-4\%$ (1)} \\
    
    \bottomrule
    \end{tabular}}
    \end{table*}
    
    \begin{figure}[t]
    \centering
    \caption{Average corporate-commit share over project life for the three trajectory patterns: \textsc{Decreasing} starts high and declines, \textsc{Increasing} starts low and climbs, \textsc{Steady} stays constant.}
    \label{fig:rq3shapes}
    \includegraphics[width=\columnwidth]{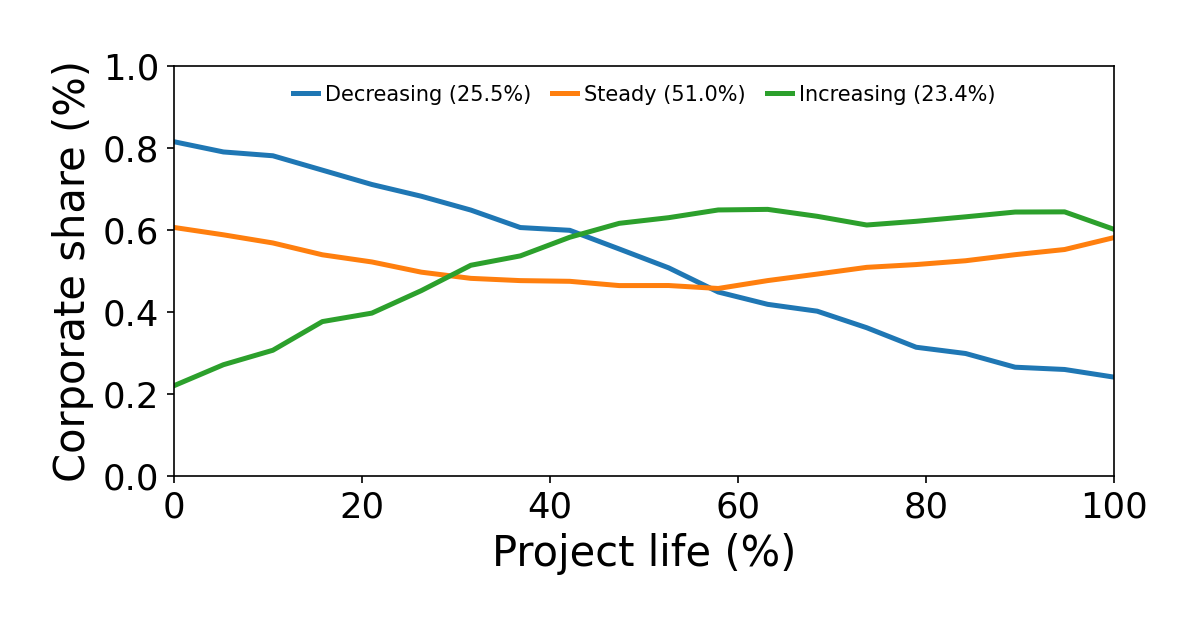}
    \end{figure}

    \subsection{Findings}
    \subsubsection{Corporate-Involvement Trajectories}
    
    \keyfinding{\chg{Corporate involvement most often} stays relatively constant over \chg{a} project's lifetime, with the \textsc{Steady} pattern being the most common in every involvement level. Where the corporate share does shift, it more often recedes than grows.}
    
    The elbow method selects three trajectory patterns, shown in Figure~\ref{fig:rq3shapes}, and the clustering achieves a silhouette score of $0.406$. \chg{The largest group} of projects \chg{follows} a \textsc{Steady} corporate-involvement trajectory (Table~\ref{tab:rq3trends}). The \textsc{Steady} corporate-involvement trajectory is most pronounced in \chg{\textsc{community-driven}} projects, where 63\% of projects' corporate trajectories remain unchanged, compared to 41\% to 46\% in the three corporate levels. Among those three corporate levels, the corporate share more often falls than rises over a project's life. The \textsc{Decreasing} pattern covers 36\% to 38\% of projects in the three corporate levels (\textsc{moderate-balanced corporate}, \textsc{majority-corporate}, and \textsc{corporate-dominated}), compared to 16\% to 22\% under the \textsc{Increasing} pattern. The four levels differ significantly in this distribution (\(\chi^2(6)=43.29\), \(p<0.001\), Cram\'er's \(V=0.12\), small).

    \begin{table}[t]
    \centering
    \small
    \setlength{\tabcolsep}{4pt}
    \caption{Trajectory-pattern distribution within each \chg{corporate involvement} level.}
    \label{tab:rq3trends}
    \resizebox{\columnwidth}{!}{%
    \begin{tabular}{@{}lrrr@{}}
    \toprule
    \textbf{Involvement level} & \textsc{Increasing} & \textsc{Steady} & \textsc{Decreasing} \\
    \midrule
    \textsc{Community-Driven}            & 16.4\% & 62.8\% & 20.8\% \\
    \textsc{Moderate-Balanced Corporate} & 22.2\% & 41.1\% & 36.7\% \\
    \textsc{Majority-Corporate}          & 21.7\% & 42.6\% & 35.7\% \\
    \textsc{Corporate-Dominated}         & 16.0\% & 46.3\% & 37.7\% \\
    \bottomrule
    \end{tabular}%
    }
    \end{table}

    \subsubsection{Code Quality}    
    Table~\ref{tab:rq3_quality} reports the median change in each code-quality metric across three dimensions, issue severity, documentation, complexity and organization, under the \textsc{Increasing}, \textsc{Steady}, and \textsc{Decreasing} \chg{patterns}.
    \keyfinding{Increasing and decreasing corporate involvement trajectories show clear opposite ends of handling issues of different severity levels. \chg{The \textsc{Increasing} pattern shows} the significantly largest reduction in critical, must-fix defects (Scott--Knott ESD, $-28\%$), and decreasing involvement the significantly largest reduction in high- and moderate-severity issues ($-13\%$ and $-16\%$).}
    
    The \textsc{Increasing} pattern shows the largest drop in critical defects out of the three patterns and the largest rise in high-severity issues ($+9\%$) and moderate issues ($+11\%$). The \textsc{Decreasing} pattern shows the opposite practice, displaying the largest reduction in high ($-13\%$) and moderate ($-16\%$) issues and the largest rise in critical defects ($+12\%$). This split may indicate that increasing corporate involvement coincides with priority on the must-fix defects that block a release, while decreasing corporate involvement coincides with attention turning to the broader backlog of high- and moderate-severity issues.
    
    \keyfinding{\chg{The \textsc{Increasing} pattern shows} the significantly largest gain in documentation (Scott--Knott ESD, $+17\%$), and \chg{the \textsc{Decreasing} pattern} the significantly largest decline ($-8\%$).} The \textsc{Increasing} pattern shows the largest rise ($+17\%$) of the three patterns in the comment-to-code ratio, while the \textsc{Decreasing} pattern shows the largest decline ($-8\%$), and \textsc{Steady} sits between the two with a moderate increase ($+3\%$). A possible explanation of the added documentation in the \textsc{Increasing} pattern is that corporate contributors bring organizational coding conventions and code review practices \cite{sarma2024effective} that place greater emphasis on readability and documentation\chg{, which could explain the} higher comment-to-code ratio.

    \keyfinding{\chg{The \textsc{Decreasing} pattern shows} the significantly largest simplification of a project's code across complexity and organization, and \chg{the \textsc{Increasing} pattern} the significantly largest growth in size and complexity.} The \textsc{Decreasing} pattern shows the largest reduction of the three patterns on every metric that separates them: cyclomatic complexity ($-5\%$), maximum nesting depth ($-4\%$), methods ($-4\%$), functions ($-3\%$), and declared methods ($-4\%$) (see Table \ref{tab:rq3_quality}). The \textsc{Increasing} pattern shows the largest growth in complexity and organization metrics including cyclomatic complexity ($+10\%$), methods ($+8\%$), and declared methods ($+7\%$), with \textsc{Steady} near zero between them. This contrast may indicate that decreasing corporate involvement coincides with consolidation of existing code into fewer, simpler units, while increasing involvement coincides with the implementation of new features that add methods and deeper control flow.
    
    \takeaway{\textbf{RQ3 Takeaway.} \chg{The \textsc{Increasing} and \textsc{Decreasing} patterns show gains in} different quality dimensions. \chg{The \textsc{Increasing} pattern shows} the largest reduction in critical defects ($-28\%$) and the largest rise in documentation ($+17\%$), alongside more high- and moderate-severity issues and larger, more complex code. \chg{The \textsc{Decreasing} pattern shows} the largest reduction in high and moderate issues and the most simplification of the code, alongside more critical defects and thinning documentation.}
\section{Discussion}\label{sec:discussion}

Our findings reveal a consistent and coherent picture of how corporate involvement \chg{relates to} open source projects: \chg{its level is associated with} \emph{who} builds a project and \emph{how} they work, but not \chg{with} \emph{what} they build. 
We discuss what this means for the companies, maintainers, and  researchers who depend on open source.

\subsection{\texorpdfstring{\chg{Stability Comes with Less Openness}}{Stability Comes with Less Openness}}

\chg{\textsc{Corporate-dominated}} projects form the most stable communities  in our dataset: lower join rates, lower leave rates, and a majority  (57\%) classified as \textsc{Stable}. Yet this stability is not the 
same as health. These projects draw the fewest newcomers of any level, 
and their retention ratio is the most negative. Stability here reflects a self-sustaining core rather than a growing community.

This finding resonates with and extends prior work. Guizani~\etal~\cite{guizani2023rules} found that companies aspire 
to move their contributors into maintainer and leadership positions within OSS projects, investing developers' time systematically. Our results \chg{are consistent with that strategy at the community level}: a project whose core is occupied by 
paid, long-tenured contributors can be harder for outsiders to enter. 
The narrow path into the core in \chg{\textsc{corporate-dominated}} projects may \chg{be linked to} companies filling the core with employees, leaving little room for volunteers.

\subsection{When a Single Company Dominates}

Across all four corporate involvement levels, a single company accounts for the majority of corporate commits \chg{in the typical project}. The Elephant Factor equals 1 at every level, and the median top-company share reaches 90\% in \chg{\textsc{corporate-dominated}} projects. This single-company dominance is not only a property of highly corporate projects: even in \chg{\textsc{moderate-balanced corporate}} projects, one company holds a median 74\% of corporate commits.

This finding stands in contrast to the coopetition dynamic that Guizani~\etal~\cite{guizani2023rules} identified as a key business advantage motivator for corporate OSS participation, the idea that 
companies collaborate on shared infrastructure while competing on features built around it. While coopetition may motivate companies to join an OSS project, our commit-level evidence suggests that once they do, balanced multi-company collaboration is the exception rather than the rule. Companies and OSS foundations designing governance structures should account for this tendency toward single-company dominance.

\subsection{\texorpdfstring{\chg{Corporate Involvement and Code Quality Trajectories}}{Corporate Involvement and Code Quality Trajectories}}

\chg{Projects whose corporate involvement rises over their life show more documentation and fewer critical defects, but also larger and more complex code.} \chg{Where it falls, the opposite pattern appears}: high- and moderate-severity issues decline and complexity simplifies, but documentation thins and critical defects increase.

The documentation finding aligns with what Guizani~\etal~\cite{guizani2023rules} observed qualitatively: 
companies explicitly invest in community relations and knowledge-sharing as part of their OSS engagement, dedicating time to open discussions, contributor summits, and nurturing the community beyond code. Our results \chg{are consistent with this investment leaving} a measurable trace in the codebase itself: rising 
corporate involvement coincides with a 17\% increase in the comment-to-code ratio. This may reflect companies recording institutional knowledge and building organizational memory that sustains the project beyond any individual contributor.

The complexity growth under rising corporate involvement is a less welcome signal. As companies deepen their investment, they \chg{may} add features and methods, the adaptive work that expands a project's scope, \chg{which would raise} metrics such as cyclomatic complexity 
and declared methods ($+7\%$). This is consistent with the business dependency motivation 
identified by Guizani~\etal~\cite{guizani2023rules} where companies contribute systematically to the projects their products depend on including expanding on their features.

\subsection{Implications}
\chg{Our findings are associations, so the actions below are suggestions for future work to test.}

\paragraph{For companies.} A company that dominates a project's corporate commits is both its backbone and \chg{a potential} single point of failure. Our findings show that this dominance is the norm, not 
an exception. Companies \chg{could} treat their eventual departure as a transition to plan: widening the contributor pipeline, documenting institutional knowledge, and cultivating a volunteer base that can sustain the project after paid investment recedes.

\paragraph{For maintainers.} The narrow path into the core of corporate-dominated projects \chg{may be} a governance risk. Maintainers \chg{could} widen it by creating explicit pathways for volunteer contributors to reach core status, setting transparent contribution criteria and monitoring the join rate as an early warning of community closure.

\paragraph{For researchers.} \chg{Corporate} involvement is a meaningful axis of variation across projects, associated with differences in community structure, contributor dynamics, and code quality. \chg{Future work can examine how governance, licensing, and foundation affiliation interact with corporate involvement.}

\section{Threats to Validity}\label{sec:threats}

\textbf{Internal Validity.} Differences across the four levels could reflect uneven maturity, activity, our two \chg{data sources}, \chg{or project traits such as governance, licensing, and foundation affiliation,} rather than corporate involvement itself. \chg{To keep the levels comparable, every level passes the same inclusion filter \cite{pantiuchina2021, kalliamvakou2016} and the same stratified sampling on language, popularity, and maturity \cite{OufEase2026_long_paper}, which gives the levels similar medians on all three, so none of them is likely to explain our results.} We also adjust the survival models for project age \cite{cox1972}. \chg{Repository data records the other traits only partially, so we control for what it allows.} \chg{RQ3 goes further: comparing each project with itself cancels every fixed trait, recorded or not, while \textsc{Steady} projects, which age under the same design, show near-zero complexity change.}

\textbf{Construct Validity.} Our corporate involvement measure rests on contributor email. We resolve identities with \chg{a deterministic method checked against two alternatives} \cite{zhu2019, amreen2020identity}\chg{ and} classify each \chg{commit's author email} with an established domain blacklist \cite{spinellis2020, zhang2022dominance, riehle2014paid}. \chg{Misclassified addresses could shift a project near a cutoff into a neighboring level, yet the project-structure differences hold after removing every project within two percentage points of a cutoff.} We chose the level boundaries after comparing several methods that reach similar fit, and the project-structure differences also hold under data-driven Jenks natural-breaks boundaries \cite{jenks1967}. \chg{Join and leave rates measure project turnover, not how long individuals stay (RQ2) or community growth.} \chg{Sensitivity analyses for the window, buffer, and 180-day thresholds are in the replication package.} We measure code quality with two complementary static-analysis tools, JetBrains' Qodana for issue severity and SciTools' Understand for structural metrics \cite{qodana, understand}, and since larger projects contain more issues, we divide issue counts by code size for a fair comparison across projects. We report associations across the levels and make no causal claims.

\textbf{External Validity.} Our findings rest on 1{,}540 active GitHub projects. We draw 385 projects per corporate involvement level for a 95\% confidence level and 5\% margin of error \cite{cochran1977sampling}, balanced across language, popularity, and maturity \cite{OufEase2026_long_paper}. The enterprise \chg{dataset} dates from 2020, so we require a recent commit from every project to keep the sample current \cite{kalliamvakou2016}. Our code-quality analysis covers only the languages Qodana and Understand support, the most widely used ones, while the community and contributor analyses read git history and apply to any language.

\section{Conclusion}\label{sec:conclusion}

In this paper, we present the first large-scale study of how corporate involvement \chg{relates to} open-source projects, across 1{,}540 projects and 11.7M commits at four \chg{corporate involvement} levels. Across all four levels, a single company contributes most of a project's corporate commits, and more corporate projects form more stable communities that fewer newcomers reach but that retain their core contributors longer. A project's corporate involvement also shifts over its life, and \chg{its growth coincides with more documentation and fewer critical defects, but larger and more complex code}. These findings open opportunities to study how projects sustain their contributor base and code quality as corporate involvement shifts.

\bibliographystyle{IEEEtran}
\bibliography{references}

\end{document}